\documentclass[10pt,conference]{IEEEtran}
\usepackage[T1]{fontenc}
\usepackage[utf8]{inputenc}
\usepackage{lmodern}
\usepackage{booktabs}
\usepackage{multirow}
\usepackage{array}
\usepackage{amsmath}
\usepackage{xcolor}
\usepackage{pgfplots}
\pgfplotsset{compat=1.17}
\usepackage[hidelinks]{hyperref}
\usepackage{url}
\usepackage{cite}

\newcommand{\uk}{Unikraft}
\newcommand{\code}[1]{\texttt{#1}}
\newcommand{\x}{$\times$}

\begin{document}

\title{Bare-Metal Unikraft on the Raspberry Pi~5:\\
A Comparison with Linux and KVM}

\author{\IEEEauthorblockN{Yutaka Matsubara}
\IEEEauthorblockA{Graduate School of Informatics, Nagoya University\\
Nagoya, Japan\\
yutaka@ertl.jp}}

\maketitle

\begin{abstract}
Unikernels on Arm are mostly evaluated inside a virtual machine, where a comparison with Linux mixes the effects of the unikernel with those of the virtual machine. We added a bare-metal platform for the Raspberry Pi~5 to \uk~0.21 and ran the same applications on the same patched \uk{} sources, built separately for each platform, directly on the board's firmware and under KVM on the board's Linux, with native Linux programs on the same board as the baseline. The platform boots from the stock firmware, drops from EL2 to EL1, uses all four Cortex-A76 cores and 7 of the 8\,GiB of RAM, and drives the board's Ethernet controller, which sits behind PCIe in the RP1 I/O chip, with a driver of our own of about 2,200 lines. Twenty-nine patches to \uk{} (2,140 added lines) cover boot, memory, SMP, PCI and virtio on Arm; ten of the defects behind them were reported upstream. On the same board, with interrupt batching, packet-processing core, clocks and the client matched, seven network servers on bare metal answer 1.14--1.24\x{} as many requests per second as native Linux on one connection and when reconnecting for every request, and 1.15--1.43\x{} on eight connections; \uk{} under KVM reaches 0.37--0.75\x{}. Two loads fall outside these ranges: Redis with 16-request pipelines (1.02\x{} on bare metal, 0.51\x{} under KVM) and HAProxy on eight connections, which its backend limits (0.99\x{} and 0.98\x{}). Reaching this comparison took five corrections, each of which first looked like a property of the unikernel or of bare metal: Linux's default interrupt batching, a missing TCP PSH flag in lwIP's vectored writes, an Ethernet-controller state that makes native Linux slower after boot than after a bulk transmit, a dentry cache \uk{} lacks, and, for SQLite, the placement of memory in DRAM, which made bare metal about 4\% slower than KVM until the heap was spread over DRAM regions as Linux does. With the heap spread, speedtest1 is level with native Linux or slightly faster (0.981\x{} the native time on bare metal, 0.993\x{} under KVM). Without networking, the SQLite unikernel occupies about 3.1\,MiB, counting its image, application included, and the allocations at boot. In our PSE51-oriented POSIX test, 39 of 60 items pass on bare metal after one fix to lib-musl, the same as under KVM; signal handlers, priority scheduling and priority-aware mutexes are missing.
\end{abstract}

\section{Introduction}

A unikernel links one application with only the operating-system components it needs into a single image that runs in one address space~\cite{mirage,osv,unikraft}. On x86 servers, \uk{} reported nginx and Redis running 10--60\% faster under KVM than on native Linux~\cite{unikraft}. On Arm, where unikernels are attractive for edge computers, the picture is thinner: prior work booted \uk{} on a Raspberry Pi~3B+ and an Ultra96-V2 and compared boot time, idle memory and power with Linux on the Pi~\cite{unikraft-emsoft}; a bachelor's thesis compared the throughput of nginx and TCP on bare-metal \uk{} with Linux on a Raspberry Pi~3B~\cite{paardekooper-thesis}; and a later study compared unikernels with containers on a Raspberry Pi~4~\cite{unikernel-arm-edge}. These comparisons have two of the three sides: native Linux, the unikernel on a hypervisor, and the unikernel on bare metal. With only two, the effects of the unikernel and those of running it in a virtual machine cannot be told apart. Measuring all three helps to distinguish them, although it does not isolate the overhead of virtualisation alone: a virtual machine also brings other network drivers, packet processing in the host and the host's memory placement. In the literature we surveyed (a non-systematic search, \S\ref{sec:related}) we found no study that measures all three on one Arm board.

This paper describes how we made that comparison possible on the Raspberry Pi~5 and what it showed. \uk{}~0.21 contains no Raspberry Pi code; its arm64 support assumes a virtual machine whose RAM is zeroed, whose devices are virtio, and whose firmware is QEMU or Firecracker. We added a ``VMM type'' for the Pi to \uk's KVM platform, so that an image boots from the stock firmware, and wrote a driver for the Ethernet controller, which the Pi~5 places behind PCIe in its RP1 I/O chip. We then ran seven network servers and SQLite in three ways on the same board: as native Linux programs, as \uk{} images under KVM, and as \uk{} images on bare metal. The two kinds of image are separate builds of the same sources, with the platform and the drivers configured for each.

The first comparisons were misleading in both directions. In most tests bare metal at first appeared 1.3--2.3\x{} faster than Linux; most of that lead came from Linux's default interrupt batching. With the batching matched, it appeared slower for memcached and nginx on eight connections; that came from a missing TCP PSH flag in lwIP and from a missing dentry cache in \uk. SQLite on bare metal was about 4\% slower than under KVM, which we finally traced to the placement of memory in DRAM, not to the CPU. We report each correction, because each is a pitfall for anyone comparing an OS with Linux on this class of hardware.

\paragraph*{Contributions}
\begin{enumerate}
\item A bare-metal platform for the Raspberry Pi~5 inside \uk's KVM platform: EL2 entry, an initial page table for the Pi's address map, RAM above 4\,GiB, SMP with a corrected GICv2 IPI target, and a way to run unattended experiments on a board without a console (\S\ref{sec:design}).
\item A driver for the Pi~5's RP1 Ethernet controller (Cadence GEM behind non-coherent PCIe), with the design decisions that made it reach the 1\,GbE limit in both directions (\S\ref{sec:gem}).
\item A same-board, three-way evaluation of eight applications with the main conditions matched, and five corrections that the comparison needed (\S\ref{sec:eval}, \S\ref{sec:pitfalls}).
\item An assessment of \uk's PSE51 support on QEMU, KVM and bare metal, and sixteen reports of the defects we found to \uk{}, lib-lwip and lwIP (\S\ref{sec:upstream}).
\end{enumerate}

\paragraph*{What this paper builds on} The application ports used here (nginx, Redis, memcached, lighttpd, HAProxy, dnsmasq and SQLite) and three of the configuration changes evaluated in Section~\ref{sec:eval} (marked in Table~\ref{tab:sqlite}) are groundwork the author did earlier for \uk{} under KVM. So are 18 patches to \uk{}~0.21.0 that all our builds start from, for example for POSIX timers and signal waiting; the 29 patches of Table~\ref{tab:patches} apply on top of them. The ports and these patches are published with this paper's artifacts. This paper does not claim them; it contributes the bare-metal platform, the driver, the bare-metal and same-board measurements, and the analysis of what the comparison measured.

\section{Background}
\label{sec:background}

\paragraph*{\uk{} on arm64} \uk{}~\cite{unikraft} builds an image from micro-libraries selected with Kconfig. On arm64 the KVM platform (\code{plat/kvm}) supports QEMU \code{virt} and Firecracker as ``VMM types''; each has its own initial page table and boot protocol. The Lxboot protocol produces an image with the Linux arm64 header, so that any loader of Linux kernels can start it, and passes the device tree in \code{x0}. We used \uk{}~0.21.0 with lib-musl (musl~1.2.3) and lib-lwip (lwIP~2.1.x)~\cite{lwip}. Its scheduler is cooperative and single-core.

\paragraph*{The Raspberry Pi 5} The Pi~5 (BCM2712) has four Cortex-A76 cores (Armv8.2) at 2.4\,GHz, a GIC-400 (GICv2) interrupt controller and, unlike earlier Pis, puts Ethernet, UARTs and GPIO in a separate chip, RP1, connected over PCIe. Its firmware loads a kernel image, passes a device tree and enters the image at EL2 through Trusted Firmware-A, which occupies the first 512\,KiB of RAM. A one-shot ``tryboot'' boots an alternative configuration once; after a reset or power loss the board returns to its normal configuration. We used a Pi~5 with 8\,GiB of RAM running Raspberry Pi OS (kernel 6.18.50, 16\,KiB pages).

\section{A Bare-Metal Platform for the Pi}
\label{sec:design}

We added a VMM type, \code{KVM\_VMM\_RPI}, to \uk's KVM platform rather than a separate platform, so that the bare-metal image shares the boot code, drivers and libraries of the virtualised images. The type selects the Lxboot protocol and position-independent code, because the firmware chooses the load address. One image boots both the Pi~4 and the Pi~5; the Pi~4 was tested only with QEMU's \code{raspi4b} model. Table~\ref{tab:patches} groups the patches.

\begin{table}[t]
\caption{Patches to \uk~0.21 (added/removed lines). ``Upstream defect'' marks patches that fix a defect also present in upstream \uk.}
\label{tab:patches}
\centering\small
\begin{tabular}{@{}p{0.62\columnwidth}rr@{}}
\toprule
Patches & $+$ & $-$ \\
\midrule
01--15 Pi boot: EL2$\rightarrow$EL1, page table, device-tree memory and reservations, PSCI optional, BSS zeroing, SMP, RAM up to 8\,GiB & 701 & 109 \\
16--20 VMM type for macOS's Virtualization.framework, PCI BAR assignment, modern virtio-pci, virtio console & 777 & 42 \\
21--29 RP1 windows, virtio-net features, MSI-X, ramfs, dentry cache, measurement registers & 662 & 26 \\
\midrule
\uk{} total (29 patches; 14 fix upstream defects) & 2,140 & 177 \\
lib-lwip (5), lib-musl (4; one vendors Arm Optimized Routines), lib-tlsf (3)$^{a}$ & 1,366 & 7 \\
\bottomrule
\multicolumn{3}{@{}p{0.95\columnwidth}@{}}{\footnotesize $^{a}$Not counting one patch to each that only changes where its sources are downloaded from, and one to lib-lwip for the initial sequence numbers (81 lines), added after the measurements of Table~\ref{tab:net}.}
\end{tabular}
\end{table}

\subsection{Boot path}
The firmware enters the image at EL2. Patch~01 adds a drop to EL1 at the very start of \code{entry64.S}, modelled on Linux's \code{init\_kernel\_el}: it is taken only if \code{CurrentEL} is EL2, sets AArch64 EL1 without VHE, gives EL1 the physical counter and timer, and stops trapping FP, SIMD, PMU and debug registers. The image then invalidates its own cache lines with the MMU off, starting at the image base rather than at the start of RAM, because the megabyte before the image belongs to the firmware and invalidating it would discard that code's dirty lines.

Three upstream defects had to be fixed first; the first stopped the boots on the board, the other two were found under QEMU. First, \uk{} did not zero its BSS on arm64; a virtual machine's RAM starts zeroed, the board's does not, so boot information in BSS held garbage and relocation wrote through it. We found this without a console by building images that reset the board through PSCI at a chosen boot stage (patch~08) and observing whether Linux came back; bisecting the stages placed the hang between two checkpoints, and filling QEMU's BSS with \code{0xa5} reproduced it. Patch~09 zeroes BSS before the boot stack is used; the defect was already reported upstream, with a fix stalled since 2022. Second, relocation with the MMU off made unaligned accesses, which fault on Device memory; building the relocation code with \code{-mstrict-align} fixes it (patch~04), and we later confirmed it as the cause of an open upstream issue about Firecracker. Third, the device-tree parser read memory nodes with fixed cell counts and ignored reserved regions, and could hand out physical page~0, indistinguishable from an allocation failure (patches~05 and~11).

The initial page table maps RAM as Normal memory with 1\,GiB and 2\,MiB blocks and the peripheral windows of both Pi generations as Device memory (Table~\ref{tab:memmap}). The 8\,GiB Pi~5's firmware reports three RAM banks; the range 3--4\,GiB, where the Pi~4 has its peripherals, is kept Device and removed from free memory (patch~15), so 7\,GiB are usable.

\begin{table}[t]
\caption{Physical address map used by the bare-metal image on the Pi~5 (identity-mapped).}
\label{tab:memmap}
\centering\small
\begin{tabular}{@{}lp{0.58\columnwidth}@{}}
\toprule
Range & Contents \\
\midrule
\code{0x0--0x7\_ffff} & Trusted Firmware-A (reserved) \\
\code{0x0--0xbfff\_ffff} & RAM 0--3\,GiB (image, device tree) \\
\code{0xc000\_0000--4\,GiB} & kept Device (Pi~4 peripherals) \\
\code{0x1\_0000\_0000--8\,GiB} & RAM 4--8\,GiB \\
\code{0x1\_fff0\_0000} & result table (outside Linux's \code{mem=8176M}) \\
\code{0x10\_0000\_0000--} & Pi~5 peripherals: UART, GIC-400, PCIe root complex, RNG \\
\code{0x1c\_0000\_0000--} & PCIe outbound window to RP1 (left by the firmware) \\
\bottomrule
\end{tabular}
\end{table}

\subsection{SMP}
Secondary cores start through PSCI \code{CPU\_ON} at EL2 and take the same drop to EL1 (patch~13). The first SMP image did not come back: \uk's GICv2 driver computed an IPI target as \code{1 \textless\textless{} (MPIDR \% 8)}, but the Pi~5's cores have MPIDRs \code{0x000}, \code{0x100}, \code{0x200} and \code{0x300}, so every IPI went to core~0. Patch~14 reads each core's own target from the banked \code{GICD\_ITARGETSR0}. Because \uk{}~0.21's scheduler is single-core, work reaches the other cores through \code{uk\_lcpu\_run()}; four cores divide a CPU-bound task into a quarter of its time (\S\ref{sec:cpu}).

\subsection{Running experiments without a console}
\label{sec:unattended}
Four mechanisms let experiments run without a console and without a person at the board:
\begin{itemize}
\item \emph{Tryboot.} Each experiment boots the image once; any reset returns the board to Linux.
\item \emph{Results in RAM.} The image writes a key--value table to the top of RAM, outside the memory Linux uses (\code{mem=8176M}), cleans the data cache and resets through PSCI. The Linux that comes back reads the table through \code{/dev/mem}. RAM contents survive the PSCI reset.
\item \emph{Watchdog.} A driver arms the BCM2712 power-management watchdog early in boot and feeds it from the main loop, so a hung image resets the board; five hung nginx runs all returned in 40--70\,s without intervention.
\item \emph{Crash handler.} On the Pi~5, \uk's crash path calls PSCI \code{SYSTEM\_OFF}, which powers the board off and stops the watchdog; a handler for the crash event resets instead.
\end{itemize}
The boot-stage timings of \S\ref{sec:resources} come from the console on the RP1 UART0, recorded with an external capture device.

\subsection{Testing under QEMU}
Thirteen QEMU tests check the patches, including the boot path on QEMU's \code{raspi4b} machine with a device tree taken from the real Pi~5 (identifiers zeroed, only the peripheral ranges moved to the emulated addresses), a BSS filled with garbage, and SMP.

\section{An Ethernet Driver for the RP1}
\label{sec:gem}

The Pi~5's Ethernet is a Cadence GEM in RP1, behind PCIe, with a Broadcom PHY. On bare metal, RP1 is not reachable at the address Linux uses, but the firmware leaves an outbound window at CPU address \code{0x1c\_0000\_0000} that maps to RP1's BARs, provided the firmware is told not to reset the PCIe link (\code{pciex4\_reset=0}). Compared with Linux, the firmware leaves the Ethernet TX and timestamp clocks stopped and the PHY's reset pad disabled. The driver enables the clocks, releases the PHY reset, finds the PHY over MDIO, and moves the root complex's inbound window so that RP1's DMA addresses (host physical address plus \code{0x10\_0000\_0000}) reach RAM. It is 2,165 lines.

PCIe on the Pi~5 is not cache-coherent, so descriptors and buffers are cleaned and invalidated explicitly. Several decisions mattered:
\begin{itemize}
\item \emph{Descriptors sharing a cache line.} GEM descriptors are 16 bytes, four to a 64-byte line. Cleaning a line after rewriting one descriptor overwrote what the controller had written to the other three. Returning RX descriptors a line at a time and not rewriting a TX line until all its descriptors are done made a transfer that had stalled at 581,080 bytes complete 256\,MiB. Later, the descriptor rings were moved to a 2\,MiB region remapped as non-cacheable.
\item \emph{Never fill the TX ring.} With one descriptor per frame, rings of 32 and 36 slots stalled, while rings of 40, 48 and 64 did not. Leaving a terminating ``used'' descriptor after the last one, as Linux's \code{macb} driver does, removed the stall and reached 928.7\,Mbit/s (one run). In a dump of one stall the controller had run past descriptors marked used and stopped beyond the unsent ones, which would follow from stale prefetched copies; we could not confirm that.
\item \emph{Ring sizes.} Raising the RX ring from 64 to 1,024 descriptors raised nginx's 1\,MiB transfers from 61.6 to 107\,MB/s, in part because lib-lwip's transmit path busy-waits without yielding and starves the receive thread under the cooperative scheduler (reported upstream). A 128-slot TX ring brought 1\,MiB transfers to 99.3\% of native.
\item \emph{Interrupts.} The GEM interrupt reaches the GIC as an RP1 MSI-X write through an inbound BAR to a message-interrupt block. The driver does not use interrupt moderation; in a test sending pairs of frames at 5.9--55.6\,\textmu{}s gaps, it left no frame unprocessed, while native Linux without moderation left 16\% of second frames at a 35.7\,\textmu{}s gap.
\item \emph{AXI pipelining.} The controller's AXI maximum pipeline register resets to one outstanding read and write, so each descriptor and buffer access over PCIe waits for the previous one; Linux sets eight. Writing Linux's value made bare-metal servers 2--8\% faster on one connection and 6--12\% on eight. In the same run, pipelined Redis and HAProxy on eight connections rose by 4\%, and Redis on eight connections fell by 8\%, which we attribute to where the client's processes ran.
\item \emph{A kicker thread} every 2\,ms restarts leftover TX and wakes the RX thread when frames are waiting. Without it, reconnect-per-request runs had p99 latencies of 0.35--1.1\,s; with it, 0.99--1.15\,ms. Why receive wake-ups were lost is not known; the evidence is a few runs (two of seven without the wake-up, none of seven with it), and we did not see the loss again in later sessions.
\end{itemize}
With a wired client the driver reaches 944\,Mbit/s receiving and 946\,Mbit/s sending.

\section{Evaluation}
\label{sec:eval}

\subsection{Method}
\paragraph*{Applications} Eight applications run on bare metal: SQLite~3.46.1 with its \code{speedtest1} benchmark, a small HTTP and TCP test server of our own, nginx~1.28.3, Redis~7.4.5, memcached~1.6.30, lighttpd~1.4.76, HAProxy~3.0.11 and dnsmasq~2.91. The application sources and their ports are the ones we had made earlier for KVM, used unchanged; each needed, for bare metal, a configuration without virtio, a runner thread (watchdog, result table, reboot), and an argument vector that replaces the 29 Linux words the firmware passes in \code{bootargs}. Native baselines are built from the same sources (memcached and dnsmasq with small changes for Linux), statically linked with glibc (SQLite dynamically).

\paragraph*{Setup} All runs used the Pi~5 described above, without a fan (SoC at 50--66\,\textcelsius{} during measurement). Native and KVM runs used Raspberry Pi OS with the performance governor during measurement; KVM used QEMU~10.0.13 with \code{-cpu host} and one vCPU, and servers reached the LAN through macvtap and vhost-net. Bare-metal images were started by tryboot. All three configurations ran on one core: native servers and their Ethernet interrupt on core~1; under KVM the whole QEMU process, including the vhost thread, and the host's Ethernet interrupt on core~1; on bare metal the driver, lwIP and the application share one core. Interrupt batching on Linux was 1\,\textmu{}s instead of the default 49\,\textmu{}s (\S\ref{sec:batching}), in the native runs and on the KVM host; Linux's NAPI settings stayed at the values of Raspberry Pi OS. Every Linux run started 180\,s after a boot. Before the ``warm'' native runs and the KVM runs, the board sent 64\,MiB with one interrupt of the Ethernet controller masked, and the interrupt was enabled again afterwards, because the transfer alone did not always change the controller's state (\S\ref{sec:twostates}). The ARM clock was 2.4\,GHz and the core clock 910\,MHz in all three; on bare metal this needs \code{force\_turbo=1}, because the firmware lowers the clocks about a minute after boot. \uk{} images were built with gcc~14.2 at \code{-O2} for Cortex-A72; native builds used the same compiler and flags. The load client was a second Pi~5 on wired 1\,GbE, its processes pinned to cores~1--3. Each configuration ran three rounds unless stated; in the runs of Table~\ref{tab:net} the sample standard deviation was at most 4.5\% of the mean (2.7\% on bare metal).

\subsection{CPU, memory and four cores}
\label{sec:cpu}
Table~\ref{tab:micro} shows microbenchmarks built identically for \uk{} and Linux. CPU-bound work runs within 0.5\% on all three. KVM is the slowest on every memory measure, with \emph{add} and \emph{triad} bandwidth about 40\% lower; we have not verified the cause. A CPU-bound task split over four cores took 0.250, 0.252 and 0.251 of its single-core time natively, under KVM and on bare metal (two runs on bare metal). Spreading the bare-metal heap over DRAM (\S\ref{sec:dram}) does not help every measure: it brings the read latency to 118.7\,ns (1.03\x{} native), so the 0.90\x{} of the table holds only without it.

\begin{table}[t]
\caption{CPU and memory microbenchmarks (mean of 3 runs, 2026-10-31; ratio to native; for CPU work on bare metal, the most frequent of 5.890--5.929\,s). Bandwidth in MB/s over 64\,MiB arrays; latency is a random cycle over 256\,MiB.}
\label{tab:micro}
\centering\footnotesize
\setlength{\tabcolsep}{3pt}
\begin{tabular}{@{}lrrr@{}}
\toprule
 & Native & KVM & Bare metal \\
\midrule
CPU work, $2\cdot10^9$ iter. (s) & 5.921 & 5.912 (0.998) & 5.890 (0.995) \\
Copy & 11,829 & 9,174 (0.78) & 11,551 (0.98) \\
Scale & 9,463 & 8,956 (0.95) & 10,186 (1.08) \\
Add & 11,942 & 7,087 (0.59) & 11,706 (0.98) \\
Triad & 11,136 & 7,104 (0.64) & 13,050 (1.17) \\
Read latency (ns) & 115.6 & 125.1 (1.08) & 103.9 (0.90) \\
\bottomrule
\end{tabular}
\end{table}

\subsection{SQLite}
\label{sec:sqlite}
SQLite's \code{speedtest1} (\code{-{}-memdb -{}-size 400 -{}-testset main}) uses no file system and no network, so it isolates the CPU, the memory system, the allocator and the C library. Table~\ref{tab:sqlite} shows how the gap closed. With \uk's default binary-buddy allocator, both \uk{} configurations took about 1.4\x{} the native time, and Firecracker~v1.17.0 gave the same as QEMU: the gap was inside the guest, not in the VMM. Replacing the allocator with TLSF, using assembly versions of \code{memcpy} and \code{memset}, and enabling speculative store bypass as Linux does for its processes (all three made earlier under KVM to match Linux's configuration) brought KVM to 1.12\x{}. We then counted instructions per function: musl's \code{memmove} and \code{memcmp} work byte by byte, and \code{strcspn} called \code{memset} for every call. Word-wise versions of the first two brought KVM to 1.015\x{}. With the Arm Optimized Routines for \code{memcpy}, \code{memmove}, \code{memset} and \code{memcmp} and a fix to \code{strcspn}, \uk{} executes 0.7\% \emph{fewer} instructions than native for the same work (user-space instructions at size~20, without clearing memory at boot), and KVM took 0.99\x{} the native time. Bare metal, however, remained about 4\% slower than KVM. \S\ref{sec:dram} explains why; the last row shows the result after the fix.

\begin{table}[t]
\caption{speedtest1, size 400 (s; ratio to native 19.88\,s). Each step includes the ones above it. The steps were measured in several sessions, some bare-metal ones with two runs.}
\label{tab:sqlite}
\centering\footnotesize
\setlength{\tabcolsep}{3pt}
\begin{tabular}{@{}>{\raggedright\arraybackslash}p{0.34\columnwidth}rr@{}}
\toprule
Step & KVM & Bare metal \\
\midrule
Binary-buddy allocator & 28.05 (1.41) & 28.31 (1.42) \\
TLSF allocator$^{a}$ & 24.85 (1.25) & 25.66 (1.29) \\
+ assembly \code{memcpy}/\code{memset}$^{a}$ & 23.50 (1.18) & 24.30 (1.22) \\
+ speculative store bypass$^{a}$ & 22.17 (1.12) & 22.96 (1.15) \\
+ word-wise \code{memcmp}/\code{memmove} & 20.19 (1.015) & 20.99 (1.056) \\
+ Arm Optimized Routines & 19.69--19.72 (0.991) & 20.49--20.50 (1.031) \\
+ \code{strcspn} fix & 19.62--19.65 & 20.47--20.49 \\
+ heap spread over DRAM regions & 19.62--20.02 (0.993)$^{b}$ & 19.52--19.53 (0.981)$^{b}$ \\
\bottomrule
\multicolumn{3}{@{}p{0.95\columnwidth}@{}}{\footnotesize $^{a}$Made earlier under KVM to match Linux's configuration; not a contribution of this paper. $^{b}$Same session as a native run of 19.885--19.911\,s (2026-10-31); ratio to that run. Only bare metal is spread; KVM's RAM is already interleaved by the host.}
\end{tabular}
\end{table}

\subsection{Network servers}
\label{sec:net}
\begin{figure}[t]
\centering
\begin{tikzpicture}
\begin{axis}[
  width=\columnwidth, height=5.2cm,
  ybar, bar width=4pt,
  ymin=0, ymax=1.6,
  ylabel={Ratio to native (warm)},
  symbolic x coords={srv1,srv8,ngx1,ngx8,red1,red8,mc1,mc8,lig1,lig8,hap1,dns},
  xticklabels={srv/1,srv/8,nginx/1,nginx/8,redis/1,redis/8,memc/1,memc/8,lighttpd/1,lighttpd/8,haproxy/1,dnsmasq},
  xtick=data, x tick label style={rotate=60,anchor=east,font=\scriptsize},
  y tick label style={font=\scriptsize}, ylabel style={font=\scriptsize},
  legend style={font=\scriptsize, at={(0.5,1.02)}, anchor=south, legend columns=2},
  extra y ticks={1}, extra y tick style={grid=major},
  enlarge x limits=0.05,
]
\addplot[fill=gray!70, error bars/.cd, y dir=both, y explicit, error bar style={red!80!black, line width=0.5pt}, error mark options={rotate=90, mark size=1.2pt, red!80!black}] coordinates {(srv1,0.70) +- (0,0.014) (srv8,0.39) +- (0,0.003) (ngx1,0.72) +- (0,0.002) (ngx8,0.44) +- (0,0.005) (red1,0.68) +- (0,0.001) (red8,0.37) +- (0,0.004) (mc1,0.68) +- (0,0.017) (mc8,0.39) +- (0,0.004) (lig1,0.72) +- (0,0.016) (lig8,0.38) +- (0,0.006) (hap1,0.75) +- (0,0.028) (dns,0.71) +- (0,0.011)};
\addplot[fill=black, error bars/.cd, y dir=both, y explicit, error bar style={red!80!black, line width=0.5pt}, error mark options={rotate=90, mark size=1.2pt, red!80!black}] coordinates {(srv1,1.14) +- (0,0.018) (srv8,1.18) +- (0,0.002) (ngx1,1.20) +- (0,0.016) (ngx8,1.43) +- (0,0.015) (red1,1.18) +- (0,0.002) (red8,1.15) +- (0,0.001) (mc1,1.17) +- (0,0.040) (mc8,1.17) +- (0,0.006) (lig1,1.19) +- (0,0.025) (lig8,1.25) +- (0,0.018) (hap1,1.23) +- (0,0.045) (dns,1.17) +- (0,0.032)};
\legend{\uk{} under KVM, \uk{} on bare metal}
\end{axis}
\end{tikzpicture}
\caption{Request rate relative to native Linux after a bulk transmit, from Table~\ref{tab:net} (/1: one connection; /8: eight connections). Error bars: standard deviation of the ratio, from the sample standard deviations of the three rounds of each system. The reconnecting loads, pipelined Redis and HAProxy on eight connections are only in the table.}
\label{fig:ratios}
\end{figure}
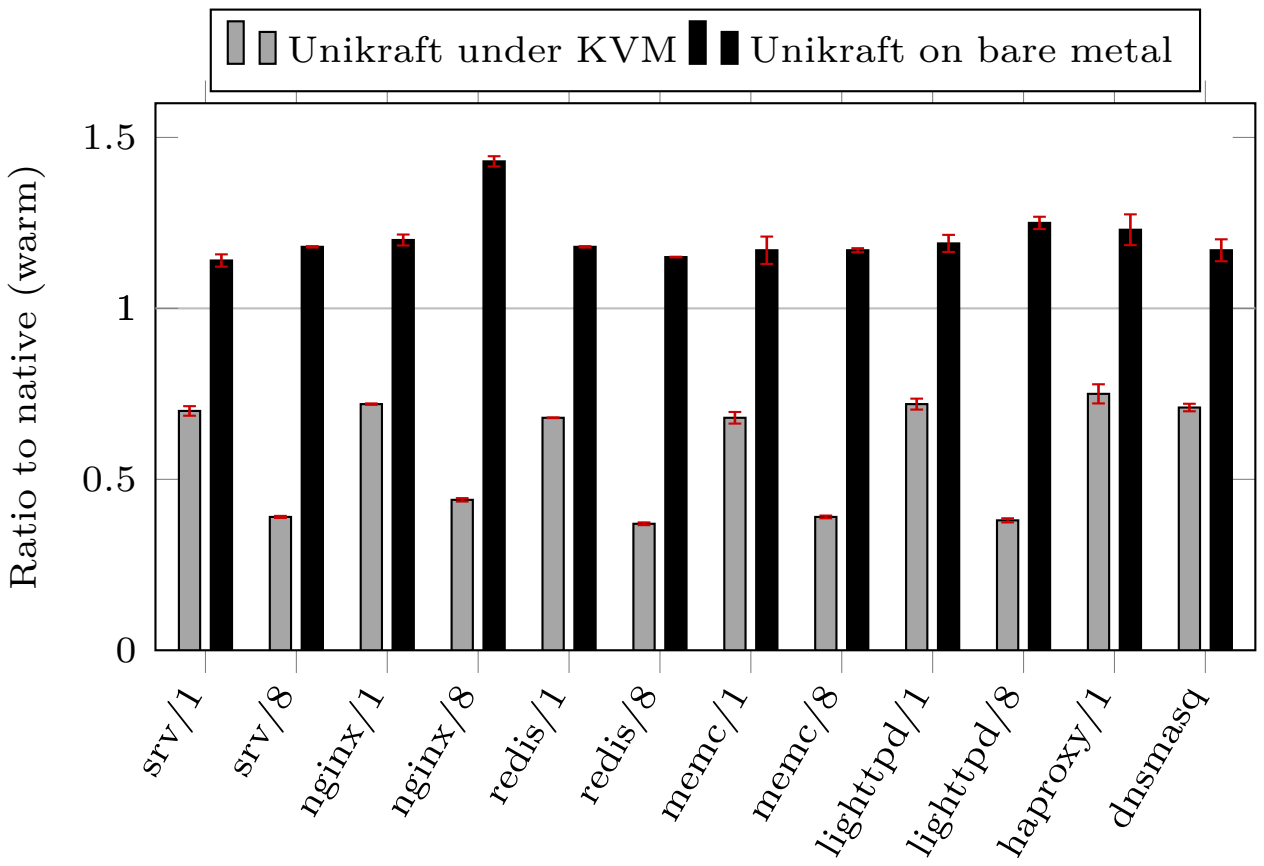

Table~\ref{tab:net} is the final three-way comparison (2026-11-08). Native Linux is shown in two states, right after a boot and after a bulk transmit from the board (\S\ref{sec:twostates}); ratios use the state after the transmit, in which native Linux is faster on eight connections. When reconnecting for each request it was 4--6\% faster right after a boot, and bare metal's ratio to that state is 1.12--1.19\x{}. Bare metal answers 1.14--1.24\x{} as many requests as native Linux on one connection and when reconnecting for each request, and 1.15--1.43\x{} on eight connections. Two loads are outside these ranges: Redis with 16-request pipelines (1.02\x{}; 0.51\x{} under KVM), and HAProxy on eight connections (0.99\x{}; 0.98\x{} under KVM), which is limited by its Python backend at about 3,000 requests per second on all three. That load also has a long tail on bare metal: with the backend's default listen backlog the 99th-percentile latency was about 2.6\,s, against 0.9\,s natively and 4\,ms under KVM; a backlog of 128 brings all three to about 4\,ms. Otherwise \uk{} under KVM reaches 0.68--0.75\x{} on one connection and when reconnecting, and 0.37--0.44\x{} on eight connections; there, the guest, the vhost thread and the host's interrupts share one core. Bulk transfers reach the 1\,GbE limit in all three. Fig.~\ref{fig:ratios} summarises the ratios and their spread; in each of its loads, the slowest of the three bare-metal rounds was at least 11\% faster than the fastest native round.

\paragraph*{Reproduction from the published sources} The images behind Table~\ref{tab:net} and Table~\ref{tab:sqlite} were built in the author's development tree. The published tree is an export of it that fetches the external sources itself; its images were checked to boot and serve, and we then repeated both measurements on the same board and client with images built only from a fresh clone of it (2026-12-19 to 2026-12-20, three rounds). Before measuring we fixed the limits: 5\% for the means and ratios of Table~\ref{tab:net}, 10\% for native right after a boot, and 1--2\% for SQLite. All 105 comparisons are within them. The means of Table~\ref{tab:net} differ by at most 3.2\% and the ratios by at most 4.5\%; both maxima are HAProxy on one connection on bare metal (1.23\x{} before, 1.17\x{} now). Booted alternately, with the client's backend and load generator fixed to separate cores, the old and the new image are equally fast, so this difference comes from the client. No other ratio differs by more than 2.4\%. SQLite took 19.87\,s natively, 19.83\,s under KVM and 19.50\,s on bare metal (0.981 of native, as before); the KVM ratio moved from 0.993 to 0.998, so we regard KVM as level with native. One KVM run reported 13 write errors in 26,360 requests. The tables keep the original values.

\begin{table*}[t]
\caption{Requests per second (dnsmasq: queries), mean of 3 rounds, 2026-11-08. Native ``boot'': measured right after a boot; ``warm'': after a bulk transmit from the board. Ratios to native warm; for bare metal, also to native boot.}
\label{tab:net}
\centering\small
\begin{tabular}{@{}llrrrrr@{}}
\toprule
Application & Load & Native (boot) & Native (warm) & KVM & \multicolumn{2}{r}{Bare metal (/warm, /boot)} \\
\midrule
Test server & 1 connection & 9,522 & 9,613 & 6,712 (0.70) & 10,918 & (1.14, 1.15) \\
 & 8 connections & 77,676 & 97,227 & 38,300 (0.39) & 114,392 & (1.18, 1.47) \\
 & reconnect per request & 4,588 & 4,413 & 3,221 (0.73) & 5,470 & (1.24, 1.19) \\
nginx & 1 connection & 8,003 & 8,008 & 5,754 (0.72) & 9,606 & (1.20, 1.20) \\
 & 8 connections & 46,819 & 58,087 & 25,334 (0.44) & 83,129 & (1.43, 1.78) \\
 & reconnect per request & 4,585 & 4,337 & 3,015 (0.70) & 5,136 & (1.18, 1.12) \\
Redis GET & 1 connection & 9,388 & 9,403 & 6,373 (0.68) & 11,060 & (1.18, 1.18) \\
 & 8 connections & 76,084 & 88,731 & 33,005 (0.37) & 102,041 & (1.15, 1.34) \\
 & 8 conn., pipeline 16 & 643,087 & 681,824 & 349,244 (0.51) & 695,438 & (1.02, 1.08) \\
memcached get & 1 connection & 9,747 & 9,989 & 6,792 (0.68) & 11,665 & (1.17, 1.20) \\
 & 8 connections & 77,632 & 90,735 & 35,374 (0.39) & 105,763 & (1.17, 1.36) \\
lighttpd & 1 connection & 8,530 & 8,508 & 6,141 (0.72) & 10,088 & (1.19, 1.18) \\
 & 8 connections & 59,450 & 81,314 & 30,925 (0.38) & 101,907 & (1.25, 1.71) \\
 & reconnect per request & 4,613 & 4,373 & 3,164 (0.72) & 5,254 & (1.20, 1.14) \\
HAProxy & 1 connection & 1,766 & 1,742 & 1,309 (0.75) & 2,141 & (1.23, 1.21) \\
 & 8 connections & 3,160 & 3,166 & 3,108 (0.98) & 3,127 & (0.99, 0.99) \\
dnsmasq & one query at a time & 9,441 & 9,460 & 6,675 (0.71) & 11,028 & (1.17, 1.17) \\
\bottomrule
\end{tabular}
\end{table*}

Where does bare metal's advantage come from? Hardware timestamps at the controllers give a partial answer for a single memcached connection, measured before the PSH fix of \S\ref{sec:psh}: the round trip on the wire, seen at the client's NIC, was 16.0\,\textmu{}s for bare metal against 30.2\,\textmu{}s for native Linux, and inside the server, from the interrupt to handing the answer to the controller, 4.7\,\textmu{}s against 16.0\,\textmu{}s (the native figure includes ftrace overhead).

\subsection{Resources and boot}
\label{sec:resources}
On bare metal, the SQLite unikernel, which has no network stack, occupies about 3.1\,MiB before the benchmark allocates its memory: a 2.6\,MiB image that includes speedtest1, and 472\,KiB allocated at boot. We did not measure the share of the OS alone. The server images take 10--13\,MiB, about 8\,MiB of it static data that the images for KVM do not have, such as the Ethernet driver's buffers. The time from clock initialisation to \code{main} is 1.52\,ms on bare metal and 1.58\,ms under KVM. Under KVM, QEMU adds 64--82\,MiB of resident memory per server, and for six of the servers the QEMU process used 1.7--3.3\x{} the CPU time of the native server process (1.5--3.0\x{} for the whole board), measured with the default interrupt batching. Application memory is not directly comparable: \uk{} counts what TLSF hands out, including thread stacks and lwIP buffers, while Linux counts touched pages; with the default binary-buddy allocator SQLite needed 917.6\,MiB, about 2.7\x{} the native peak of 343.7\,MiB, and with TLSF 349.3\,MiB.

Boot on bare metal is dominated by the hardware. From Linux's reboot message to the start of the firmware's counter takes 6.06--6.31\,s; from there to \uk's clock initialisation 0.544\,s (1.78\,s if the allocator zeroes all of RAM); and from there to \code{main} 4.81--4.91\,s, of which 3.1\,s is waiting for the Ethernet link and about 1\,s is DHCP (two runs; 5.4 and 6.2\,s in a later session). With a static address and without waiting for the link, \code{main} starts after 0.68\,s and the server can answer once the link is up, about 3.4--3.6\,s.

\section{What the Comparison Measured}
\label{sec:pitfalls}

Each of the following first looked like a property of \uk{} or of bare metal.

\subsection{Linux's interrupt batching}
\label{sec:batching}
The first matched comparison (2026-11-04) showed bare metal 1.30--1.75\x{} faster than native on one connection and up to 2.31\x{} on eight, although nginx on eight connections was already slower (0.80\x{}). Raspberry Pi OS batches the GEM's interrupts for up to 49\,\textmu{}s by default; our driver does not batch. With batching reduced to 1\,\textmu{}s on Linux (0 strands frames in the ring and causes 200\,ms retransmission stalls), native Linux became 1.22--1.57\x{} faster on one connection and 1.31--2.10\x{} on eight (HAProxy, limited by its backend, did not change), and bare metal's lead on one connection fell to 0.91--1.22\x. A default chosen for throughput per CPU on a desktop had been measured as a property of the kernel.

\subsection{A missing TCP PSH flag}
\label{sec:psh}
With batching matched, bare metal was \emph{slower} than native for memcached and nginx on eight connections (0.59\x{} and 0.63\x). We tested and refuted three explanations in turn (batching at the client's NIC; the server holding answers; the controller's AXI pipelining, which explained only about 2 of 11.6\,\textmu{}s on one connection). Hardware timestamps finally showed the answers leaving the board promptly and waiting in the client's kernel. lwIP sent the last segment of a vectored write (\code{writev}/\code{sendmsg}) without the TCP PSH flag; with the settings of Raspberry Pi OS on the client, Linux's generic receive offload holds segments without PSH until a 20\,\textmu{}s flush timer. All 363,828 bare-metal memcached answers in one capture lacked PSH. Setting PSH on the last segment raised bare-metal memcached on eight connections by 90\% and nginx by 51\%. The defect is in lwIP's core; we reported it to lib-lwip and, after reproducing it with unmodified lwIP, to lwIP itself.

\subsection{Two states of native Linux}
\label{sec:twostates}
Native Linux's request rate on eight connections depended on history: after a boot it was in a ``low'' state, and a bulk transmit usually moved it to a ``high'' state that lasted until the next boot or until the interface was taken down (lighttpd: 59,450 against 81,314 requests per second). In the low state the controller raises a TX-used-bit-read interrupt for almost every frame, about one interrupt per request; masking only that interrupt ended the low state within 1\,ms in four of four boots. The low state also ended by itself in about one of ten 8\,s runs. Which internal state of the controller this is cannot be read from the registers the driver uses. Because the default settings guarantee neither state, we report both and use the one after a transmit, which is the faster one on eight connections, as the reference; bare metal's advantage on eight connections is 1.34--1.78\x{} against the state after boot (1.08\x{} for pipelined Redis, 0.99\x{} for HAProxy).

\subsection{A dentry cache}
On eight connections, bare-metal nginx was only 1.01--1.03\x{} native while the other servers were faster. nginx resolves a five-component path twice per request, and \uk's \code{vfscore} frees a directory entry when its last reference is closed, so every request walked the path again. A cache of 64 unused entries (patch~29), alternated with the uncached build in six runs, raised the ratio to 1.41--1.43\x{} with no overlap between the ranges, and added no measurable memory. Upstream \uk{} has no such cache.

\subsection{Placement in DRAM}
\label{sec:dram}
After the allocator and string-function work, bare metal still took about 4\% longer than KVM for speedtest1. At size~20, where the difference is 2.4\%, the PMU showed the same instruction count, the same memory accesses and the same cache, bus and L3 traffic, but 14\% longer back-end stalls, accounting for 86\% of the extra cycles. We ruled out EL1 configuration, interrupts, code placement, firmware settings and clocks, implementation-defined CPU and cluster registers (writing them required building our own Trusted Firmware-A, because the stock one stops the board on any write), mapping granularity and periodic interrupts.

The difference lay in physical placement. Raspberry Pi OS boots with \code{numa=fake=8 numa\_policy=interleave}, which splits RAM into eight 1\,GiB regions and alternates allocations between them; a KVM guest's RAM is made of such pages. With the guest's RAM placed in three of the eight regions, filled one after another instead of interleaved, the KVM guest became 3.3--3.7\% slower, most of its 4.4\% lead. Conversely, spreading the bare-metal heap over seven 1\,GiB regions made bare metal 3.3\% faster with 4\,KiB pages and 4.6\% faster with 64\,KiB units, ending 1.9\% faster than native (Table~\ref{tab:sqlite}). Timing measurements suggest that physical address bits 12, 30 and 31 select the DRAM bank and that writes slow down when different rows of the same bank are mixed: with 1, 2 and 4 banks, writes ran at 3.64--3.66, 6.50--6.59 and 11.02--11.05\,GB/s. In a trace of speedtest1 taken under emulation, with simulated caches and this map, consecutive DRAM writes to the same bank but another row fell from 56.8\% to 7.7\% when the heap was spread. The map rests on timing, not on documentation. A replay of the trace, with one parameter fitted to the total run time, gives about 86\% of the measured difference, so other contributions are not excluded.

The general lesson is that a bare-metal OS inherits none of the memory-placement policy that the Linux host gives its guests, and on this board that policy is worth several percent.

\section{Assessment of POSIX PSE51 Support}
\label{sec:pse51}

PSE51, the smallest profile of IEEE~1003.13-2003, assumes a single multi-threaded process without file system or users, which matches a unikernel's model. We used it to see whether bare metal offers applications the same POSIX functions as KVM, and what is missing compared with Linux. We checked \uk{} in two ways. A source check looks up 206 functions in 25 option groups (taken from Zephyr's tables~\cite{zephyr-posix}) in musl~1.2.3, checks whether lib-musl builds the defining file, and lists the system calls it uses that no \uk{} library implements. A test program then runs about 60 items, each with a time limit so that a missing feature fails instead of hanging.

\begin{table}[t]
\caption{PSE51 test items passing (OK), failing (NG) and limited (L).}
\label{tab:pse51}
\centering\footnotesize
\begin{tabular}{@{}lrrr@{}}
\toprule
Environment & OK & NG & L \\
\midrule
\uk{} 0.21.0, QEMU (emulated)$^{a}$ & 28 & 30 & 1 \\
\uk{} with our patches, QEMU (emulated)$^{b}$ & 39 & 20 & 1 \\
\quad same image, KVM on the Pi~5 & 39 & 20 & 1 \\
\quad Pi~5 bare metal (with TCB fix) & 39 & 20 & 1 \\
Linux 6.18, glibc 2.41, root & 61 & 0 & 0 \\
Linux 7.0, musl 1.2.5, root & 60 & 1 & 0 \\
\bottomrule
\multicolumn{4}{@{}p{0.95\columnwidth}@{}}{\footnotesize $^{a}$With four build fixes, no PIE, entered at EL1. $^{b}$The 18 earlier patches and those of Table~\ref{tab:patches}; the gain over 0.21.0 comes from the earlier ones. The totals differ because some items run only if an earlier step succeeds.}
\end{tabular}
\end{table}

Table~\ref{tab:pse51} shows the results. On bare metal every item gave the same result as under KVM and QEMU, but only after a fix: lib-musl initialises a thread's control block for the main thread only partly, leaving the other fields with whatever the allocator returns. Virtual machines start with zeroed RAM and hide this; on the board, \code{flockfile(stdout)} wrote through a garbage pointer. Zeroing the block was enough for our test. We submitted a fix to lib-musl (pull request \#101).

Of the 20 remaining failures, 19 come from \uk: signal handlers never run in natively linked applications, because \uk{} delivers signals on the system-call exit path that function-call system calls bypass; the cooperative scheduler offers no priority scheduling; there are no priority-inheritance mutexes; named semaphores and shared memory fail for lack of \code{/dev/shm} and of writable shared file mappings; \code{poll} rejects a null descriptor array; and the CPU-time clocks fail. The remaining failure, priority-ceiling mutexes, comes from musl, and fails with musl on Linux too. Upstream~0.21.0 additionally lacks working \code{clock\_nanosleep} for most clocks, POSIX timers, \code{sigtimedwait} with musl's signal-set size, and the \code{mlock} family. This is not a formal conformance test. The table counts test items, not PSE51 functions: some items that pass, such as barriers and read-write locks, are not in the 2003 profile, and the test does not cover \code{posix\_devctl} and the sporadic server, which \uk{} lacks. The main PSE51 gaps are signal handlers, priority scheduling and priority-aware mutexes.

\section{Reports to Upstream}
\label{sec:upstream}

We reported the defects of Table~\ref{tab:upstream} to \uk{}, lib-lwip and lwIP in sixteen reports. Before filing the fifteen reports of 2026-11-24, we checked that each defect was still present in the source of the then-current \uk{} staging branch and that each proposed patch applied; we did not build or run that branch, and three reports carry no patch. The two defects in lwIP itself were reproduced with unmodified lwIP (bugs \#69095 and \#69096 in its tracker).

\begin{table}[t]
\caption{Defects reported upstream on 2026-11-24 and 2026-12-20.}
\label{tab:upstream}
\centering\footnotesize
\setlength{\tabcolsep}{3pt}
\begin{tabular}{@{}p{0.27\columnwidth}p{0.48\columnwidth}l@{}}
\toprule
Component & Defect & Form \\
\midrule
ukreloc (arm64) & unaligned access with MMU off; PIE images never boot & comment \\
FDT boot info & fixed memory cell counts; reserved memory ignored & issue \\
PL011 driver & disabled UARTs registered as consoles & issue \\
arm64 entry & BSS not zeroed & comment \\
GICv2 & IPI target from MPIDR & issue \\
posix-tty & null dereference without console & issue \\
posix-process & shutdown waits for itself & issue \\
ukboot & empty bootargs give \code{argc} 0 & issue \\
PCI (arm64) & BARs not assigned & issue \\
virtio console & Kconfig; output lost on full ring & issue \\
virtio-net & unoffered feature; \code{FEATURES\_OK} unchecked & issue \\
lib-lwip & TX busy loop without yield & issue \\
lib-lwip & TIME\_WAIT connections unbounded & comment \\
ramfs & grown file exposes old data & comment \\
lwIP & no PSH on vectored writes & issue, bug \\
lwIP & initial sequence numbers can go backwards & bug \\
\bottomrule
\end{tabular}
\end{table}

\section{Discussion and Limitations}
\label{sec:discussion}

\paragraph*{What the advantage means} Bare metal's 1.14--1.43\x{} is the advantage of a single-core, cooperatively scheduled stack without a kernel boundary, with an interrupt-driven driver that does not batch, over Raspberry Pi OS's general-purpose kernel with 1\,\textmu{}s interrupt batching, the performance governor and its packet work confined to the server's core. With many requests in flight per wake-up (pipelined Redis) it almost disappears. It is not a claim that \uk{} is faster than Linux in general: Linux can spread packet processing over cores, which our bare-metal platform cannot, because the scheduler is single-core. The comparison also relies on changes upstream \uk{} lacks (the PSH fix, the dentry cache, the AXI setting, our driver).

\paragraph*{What the KVM results mean} The difference between KVM and bare metal is that of two whole configurations, not the overhead of virtualisation alone. Under KVM the servers use virtio-net, vhost-net and macvtap, the host handles the Ethernet interrupt on the same core, and the host places the guest's memory; on bare metal the image contains the Ethernet driver and places its own memory.

\paragraph*{Threats to validity} One board, one client and one 1\,GbE link were used, also for the reproduction from the published sources (\S\ref{sec:net}); most results are means of three rounds, and some diagnostic measurements are single runs. Several mechanisms are inferred rather than identified: the DRAM bank map, the controller state behind native Linux's two states, the TX stall, and the occasional lost receive wake-up. Memory figures of \uk{} and Linux count different things. The native baseline is a full desktop distribution. Some conditions are not matched: only the \uk{} images are position-independent and have \uk's internal assertions enabled; the servers' heap on bare metal is not spread over DRAM, which changed the test server by at most 2\%; and bare metal runs on core~0, the others on core~1.

\paragraph*{Practical lessons} (1)~Match interrupt batching, packet-processing cores, clocks and the client before comparing request rates; on this board batching changed some rates by a factor of up to 2.1, the packet-processing core by up to 42\%, the client's cores one case by 20\% (Redis on eight connections), and the core clock most rates by a few percent. (2)~Capture with hardware timestamps on both ends before attributing latency. (3)~On bare metal, reproduce the host's memory-placement policy or report it. (4)~Test on hardware whose RAM is not zeroed at boot; two of the defects we hit (BSS and the thread control block) are invisible in virtual machines.

\section{Related Work}
\label{sec:related}

Unikernels such as MirageOS~\cite{mirage}, OSv~\cite{osv}, Nanos~\cite{nanos} and \uk~\cite{unikraft} target virtual machines; \uk's evaluation on x86 showed nginx and Redis faster under KVM than on native Linux, and left performance on Arm boards for future work~\cite{unikraft}. \uk{} was booted on a Raspberry Pi~3B+ and an Ultra96-V2 in 2020~\cite{unikraft-emsoft}; we found no Raspberry Pi code in the releases we checked (0.16.3 and 0.21.0). The closest work to ours is the thesis of Paardekooper~\cite{paardekooper-thesis,unikraft-rpi3}, who brought that platform to \uk{}~0.16.3 on a Pi~3B with a GPL Ethernet driver and compared it with Raspberry Pi OS Lite limited to one core on the same board. Bare-metal nginx answered up to 25\% more requests per second than Linux on one connection, but 20--78\% fewer on ten, and TCP throughput was 16\% lower; the thesis leaves the cause of the loss on ten connections open. We see the same order on one connection and the opposite one on eight, after the corrections of \S\ref{sec:pitfalls}; with a different board, driver, \uk{} version and network speed, we cannot say whether the same causes were at work there. The thesis does not measure \uk{} under a hypervisor. Kaiser et al.\ compared unikernels with Docker containers on a Raspberry Pi~4~\cite{unikernel-arm-edge}. On Arm virtualisation, Dall et al.\ showed that hypervisor design matters more for application performance than fast transitions~\cite{dall-isca}, and that redesigning KVM/ARM to make transitions cheaper lowers the overhead of applications~\cite{dall-atc}. Our KVM results, with guest, vhost and host interrupts on one core, do not separate these costs.

\section{Conclusion}

With 29 patches on top of our earlier ones and an Ethernet driver of about 2,200 lines, \uk{}~0.21 runs on the Raspberry Pi~5 without a hypervisor, and builds of the same sources run under KVM. On the same board, with the main conditions matched, seven network servers on bare metal answer 1.14--1.43\x{} as many requests as native Linux, and 0.37--0.75\x{} under KVM; pipelined Redis and backend-limited HAProxy on eight connections show no such advantage (1.02\x{} and 0.99\x). SQLite is no longer slower than native once the heap is spread over DRAM as Linux spreads its pages (0.981\x{} the native time). Most of the work of the comparison was finding out what each early result was actually measuring.

\paragraph*{Availability} The patches, drivers, application ports, scripts and the measurement record from which the numbers of the evaluation are taken are at \url{https://github.com/ertlnagoya/unikraft-baremetal-arm}. The raw logs are not included.

\paragraph*{Use of AI} This work, including the code, the measurements and the text, was carried out with an AI coding agent (Claude, Anthropic) under the author's direction. The author takes full responsibility for the content.

\bibliographystyle{IEEEtran}
\bibliography{refs}

\end{document}